\documentclass[a4paper,11pt]{article}
\usepackage{pos}
\usepackage{graphicx}

\title{In-medium scale evolution of energy correlators for heavy-ion phenomenology
}

\author*[a]{Bianka Me\c caj}

\affiliation[a]{Theoretical Division T-2, Los Alamos National Laboratory, Los Alamos, NM 87545, USA}

\emailAdd{bmecaj@lanl.gov}

\abstract{Energy-energy correlators (EECs) provide a direct connection between the angular distribution of energy inside jets and the underlying dynamics of QCD radiation. In this work, we investigate how this connection is modified in the presence of a QCD medium. Within the framework of soft-collinear effective theory with Glauber gluons, we calculate the medium-induced corrections to the quark and gluon EEC jet functions at first order in opacity and resum large logarithms at leading logarithmic accuracy. We find that the scale associated with Landau-Pomeranchuk-Migdal interference separates two distinct angular regimes, below which the anomalous dimensions governing the EEC evolution receive medium-induced corrections and above which the evolution remains vacuum-like. We also identify a Coulomb logarithmic enhancement of the non-contact contribution, regulated by the medium screening mass. We explore the phenomenological implications of these results in small collision systems, where the medium-modified evolution leads to a suppression of the EEC at small angles, particularly for jets of lower transverse momentum. We compare our results with preliminary ALICE measurements in $p$-Pb collisions and present predictions for O-O collisions, illustrating the potential of energy correlators to probe the dynamics of collinear radiation in nuclear matter.}

\FullConference{13th International Conference on Hard and Electromagnetic Probes of High-Energy Nuclear Collisions (HardProbes2026)\\
21-26 June 2026\\
Nashville, Tennessee, USA\\}

\begin{document}
\begin{flushright}
    \small LA-UR-26-29761
\end{flushright}
\maketitle

\section{Introduction}
Energy correlators characterize the angular distribution of energy in hadronic final states. For particles inside a reconstructed jet, the two-point energy-energy correlator (EEC) is defined as 
\begin{equation}
 \frac{1}{\sigma_{\rm jet}}\frac{d\Sigma}{d\theta}
 =\frac{1}{\sigma_{\rm jet}}\int d\sigma_{\rm jet}
 \sum_{i,j\in{\rm jet}}\frac{p_{T,i}p_{T,j}}{p_{T,\rm jet}^{2}}
 \delta(\theta-\theta_{ij})\,,
 \label{eq:eec}
\end{equation}
where $p_{T,i}$ and $p_{T,\rm jet}$ denote the transverse momenta
of constituent $i$ and the jet, respectively, and $\theta_{ij}$
is the angular separation between constituents $i$ and $j$.
Here $\sigma_{\rm jet}$ is the inclusive jet cross section within the selected kinematic range. The sum runs over ordered pairs of jet constituents, including the self-correlations $i=j$ at $\theta=0$, which are required for infrared-collinear safety of the full angular distribution. The small angle limit of (\ref{eq:eec}) is particularly interesting because it admits a light-ray operator product expansion and its leading angular dependence is governed by the twist two, spin 3 operators in QCD \cite{Hofman:2008ar, Kologlu:2019mfz}. Consequently, the scale evolution of the EEC is governed by the spin-three moment of the collinear evolution kernels \cite{Dixon:2019uzg, Lee:2022uwt}. This provides a direct connection between the angular dependence of the observable and the anomalous dimensions of the underlying QCD operators. In nuclear collisions, interactions between the jet and the medium introduce additional scales and can modify this evolution in non-trivial ways across different angular regions. Here we summarize the results of Ref.~\cite{Ke:2025ibt} for the medium-induced corrections to the two point energy correlator and its evolution at first order in the opacity expansion. We focus on a thin-medium hierarchy relevant to small collision systems, where the medium corrections can be treated perturbatively and large angular logarithms can be resummed systematically.      
\section{In-medium factorization of the two point energy correlator}
\begin{figure}[htbp]
    \centering
    \includegraphics[width=0.53\linewidth]{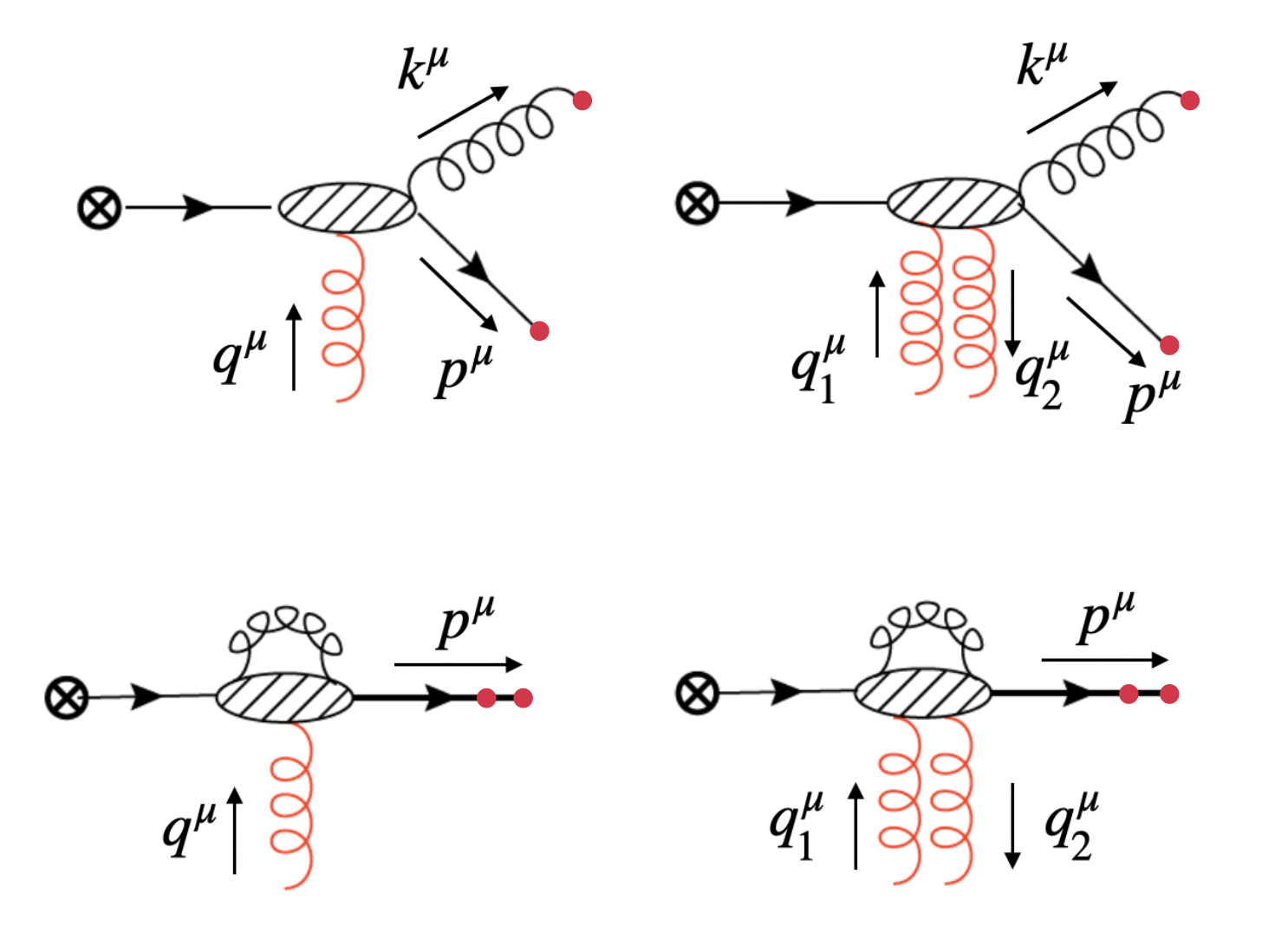}
    \caption{Feynman diagrams contributing to the quark EEC jet function at first order in opacity: RR (top left), RV (top right), VR (bottom left), and VV (bottom right). The red gluons represent Glauber exchanges between the jet and the medium, while the red dots denote the energy weights of the outgoing particles.}
    \label{fig:eec}
\end{figure}

For a high-energy jet moving through Quark-Gluon Plasma (QGP) the interactions of the jet with the medium can be described using Soft-Collinear Effective Theory with Glauber gluons (SCET$_{\rm G}$) \cite{Ovanesyan:2011xy}. Within this framework, the collinear particles in the jet interact with the QCD medium via soft Glauber gluon exchanges. In the thin medium limit, the dynamics of jet propagation through the medium factorize from the underlying hard scattering and the medium effects are encoded in corrections to the vacuum EEC jet functions
\begin{equation}
\label{eq:EECfactorized}
\frac{d\Sigma}{d\theta\, dp_T\, dy}
=
\begin{aligned}[t]
& \sum_{a,b,c}\!\int\! dx_a\,dx_b\,dz_J\;
f_{a/A}(x_a,\mu)\, f_{b/B}(x_b,\mu)\;
\mathcal{H}_{ab\to c}\!\left(\tfrac{p_T}{z_J},\,y,\mu\right) \\
& \quad \times \Big[
\mathcal{J}_{\rm EEC, c}^{\rm vac}(\theta;\,z_J,\,p_T, R,\mu)
+ \mathcal{J}_{\rm EEC, c}^{\rm med}(\theta;\,z_J,\,p_T, R,\mu;\,L,m_{\rm eff})
\Big]\,,
\end{aligned}
\end{equation}
where $f_{a/A}$ and $f_{b/B}$ are the parton distributions of the incoming hadrons or nuclei, $\mathcal H_{ab\to c}$ describes the production of the hard parton $c$, and $\mathcal J_{{\rm EEC},c}^{\rm med}$ and $\mathcal J_{{\rm EEC},c}^{\rm vac}$ are the medium and vacuum EEC jet functions, respectively. We calculate the medium-induced contribution analytically at one loop for quark and gluon initiated jets, by integrating the TMD splitting functions at first order in opacity~\cite{Ke:2024ytw, Ovanesyan:2011kn} with the appropriate EEC energy weights and angular measurement. As an example in Fig.~\ref{fig:eec} we show the Feynman diagrams that contribute to the one-loop quark EEC jet function. For a splitting into momentum fractions $x$ and $1-x$, the non-contact terms correlate the two daughter partons at finite angular separation with weight $2x(1-x)$ and receive contributions from the real-real and real-virtual channels. The contact terms involve the self-correlations, weighted by $x^2$ and $(1-x)^2$, and receive contributions from all four real/virtual combinations. 

Two medium scales of particular relevance to our calculation are the screening mass $m_{\rm eff}$, which regulates the infrared behavior of the Glauber gluon exchanges, and the Landau-Pomeranchuk-Migdal (LPM) scale, $M_{\rm LPM}^{2}\sim 2p_T/L_{\rm eff}$, where $L_{\rm eff}$ is the effective medium length. We focus on energetic jets propagating through thin media, for which the screening and transverse momentum broadening scales are much smaller than both $p_T\theta$ and $M_{\rm LPM}$, with $M_{\rm LPM}\ll p_TR$. For $p_T\theta\ll M_{\rm LPM}$, a method of regions analysis reveals a logarithmic enhancement of the non-contact contribution, known as the Coulomb logarithm. Its origin can be understood from the characteristic transverse momentum integral
\begin{equation}
 \int_0^{M_{\rm LPM}^{2}} dq_\perp^{2}\,
 \frac{q_\perp^{2}}{(q_\perp^{2}+m_{\rm eff}^{2})^{2}}
 =
 \ln\frac{M_{\rm LPM}^{2}}{m_{\rm eff}^{2}}
 + \mathcal{O}(1),
 \qquad m_{\rm eff}^{2}\ll M_{\rm LPM}^{2}.
 \label{eq:coulomb_log}
\end{equation}
The screening mass here regulates the infrared region, while the LPM interference sets the upper scale parametrically. At the order considered here, the non-contact contribution is finite and does not require further renormalization. On the other hand the contact contribution has no Coulomb enhancement, but integration over the longitudinal momentum fraction generates $\frac{1}{\epsilon}$ poles. These poles determine the medium-induced corrections to the EEC anomalous dimensions, which we discuss further in the next section.

\section{Medium-modified scale evolution}

The renormalization of the EEC jet functions reveals two distinct regimes of collinear evolution. The anomalous dimensions receive medium-induced corrections below the LPM scale, while above this scale they remain those of the vacuum. At first order in opacity, we find
\begin{equation}
 \gamma_{ji}(N)=
 \begin{cases}
 \gamma_{ji}^{\rm vac}(N)+\Delta\gamma_{ji}^{\rm med}(N),
 &\Lambda_{\rm QCD}/p_T\ll\theta\ll\theta_{\rm LPM},\\[2pt]
 \gamma_{ji}^{\rm vac}(N),
 &\theta_{\rm LPM}\ll\theta\ll R.
 \end{cases}
 \label{eq:gamma}
\end{equation}
Here $N$ is the Mellin index, with $N=3$ relevant for the two-point EEC, and $\theta_{\rm LPM}\simeq\sqrt{8\pi/(p_TL_{\rm eff})}$ is the characteristic angle separating the two evolution regimes. The medium-induced corrections to the quark and gluon anomalous dimensions are given explicitly by
\begin{equation}
 \begin{aligned}
 \Delta\gamma_{qq}^{\rm med}(N)
 &=w_{\rm med}\left[2(N-1)C_FC_A+C_F^2\right],
 &\Delta\gamma_{gq}^{\rm med}(N)
 &=-w_{\rm med}C_F^2,\\
 \Delta\gamma_{gg}^{\rm med}(N)
 &=w_{\rm med}\left[2(N-1)C_A^2+2N_fT_FC_F\right],
 &\Delta\gamma_{qg}^{\rm med}(N)
 &=-2w_{\rm med}N_fT_FC_F,
 \end{aligned}
 \label{eq:delta-gamma}
\end{equation}
where $C_F$, $C_A$, and $T_F$ are the usual QCD color factors and $N_f$ is the number of active quark flavors. The dependence on the medium properties is encoded in the dimensionless parameter
\begin{equation}
 w_{\rm med}=4\pi\alpha_s(\mu^2)\kappa^{\rm med}
 =\frac{4\pi\alpha_s(\mu^2)\rho_{\rm eff}L_{\rm eff}}{2p_T/L_{\rm eff}}
 \ll1\,.
 \label{eq:wmed}
\end{equation}
The dependence of $w_{\rm med}$ on the jet transverse momentum and the medium properties suggests that modifications to the collinear evolution become more pronounced for jets of lower transverse momentum and longer paths through the medium. 

For $p_T\theta\ll M_{\rm LPM}\ll p_TR$, the resummation of large logarithms is done in two stages. The evolution is initialized at the angular scale $\mu_\theta\sim p_T\theta$ with the vacuum EEC jet functions as boundary conditions. The medium-induced corrections to the anomalous dimensions enter the evolution between $\mu_\theta$ and $M_{\rm LPM}$, generating logarithmically enhanced medium contributions. At the LPM scale, the evolved jet functions are matched onto the fixed-order calculation by including the finite medium corrections. The subsequent evolution of the full in-medium jet functions up to the jet scale $\mu_R\sim p_TR$ is governed by the vacuum anomalous dimensions. For $M_{\rm LPM}\ll p_T\theta\ll p_TR$, no medium modification of the anomalous dimensions is required, and the medium effects enter through the fixed-order boundary conditions at the angular scale.
\section{Phenomenology in p-Pb and O-O collisions}

\begin{figure}[!htbp]
 \centering
\centering
\makebox[\textwidth][c]{%
 \includegraphics[width=0.46\textwidth]{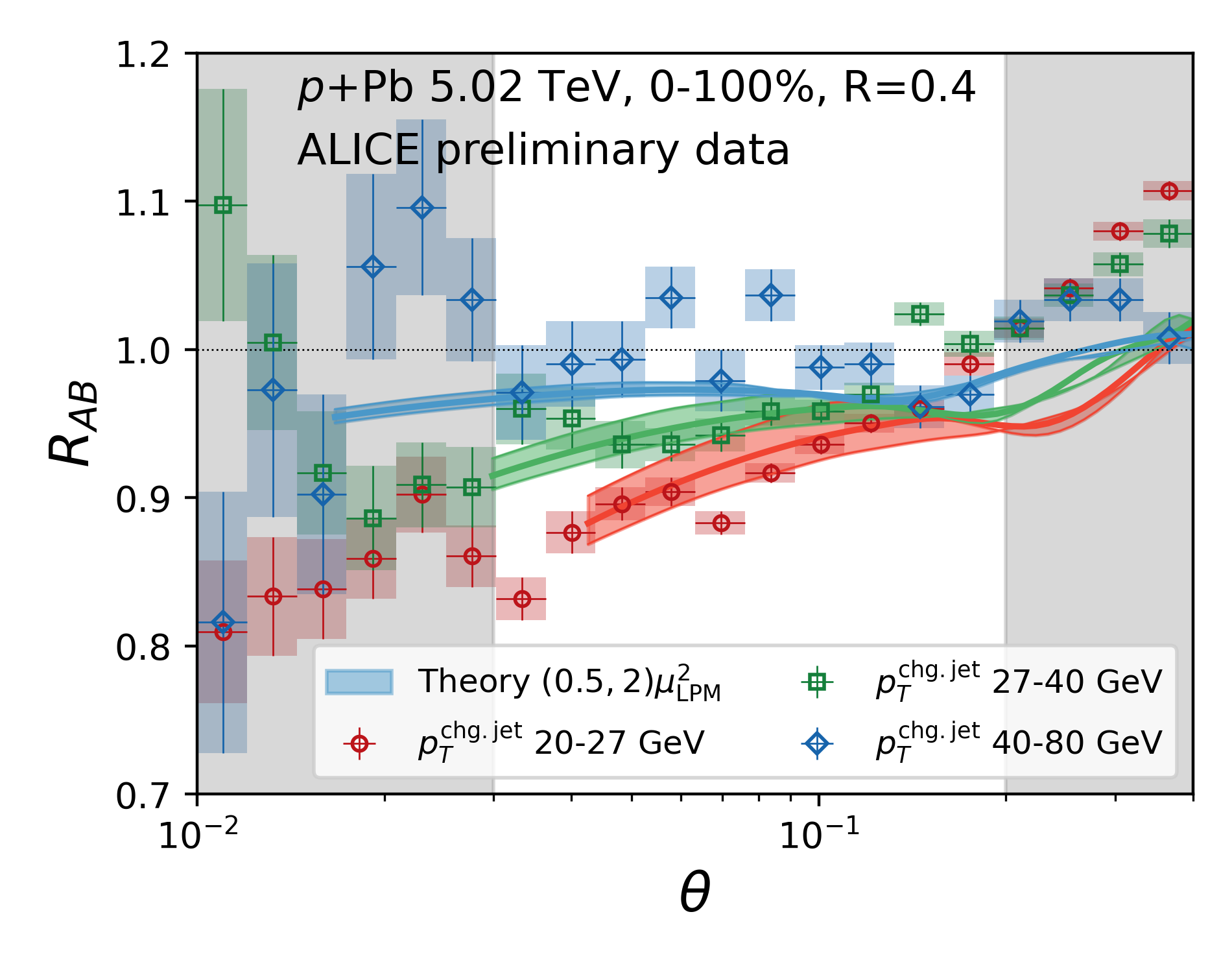}%
 \includegraphics[width=0.64\textwidth]{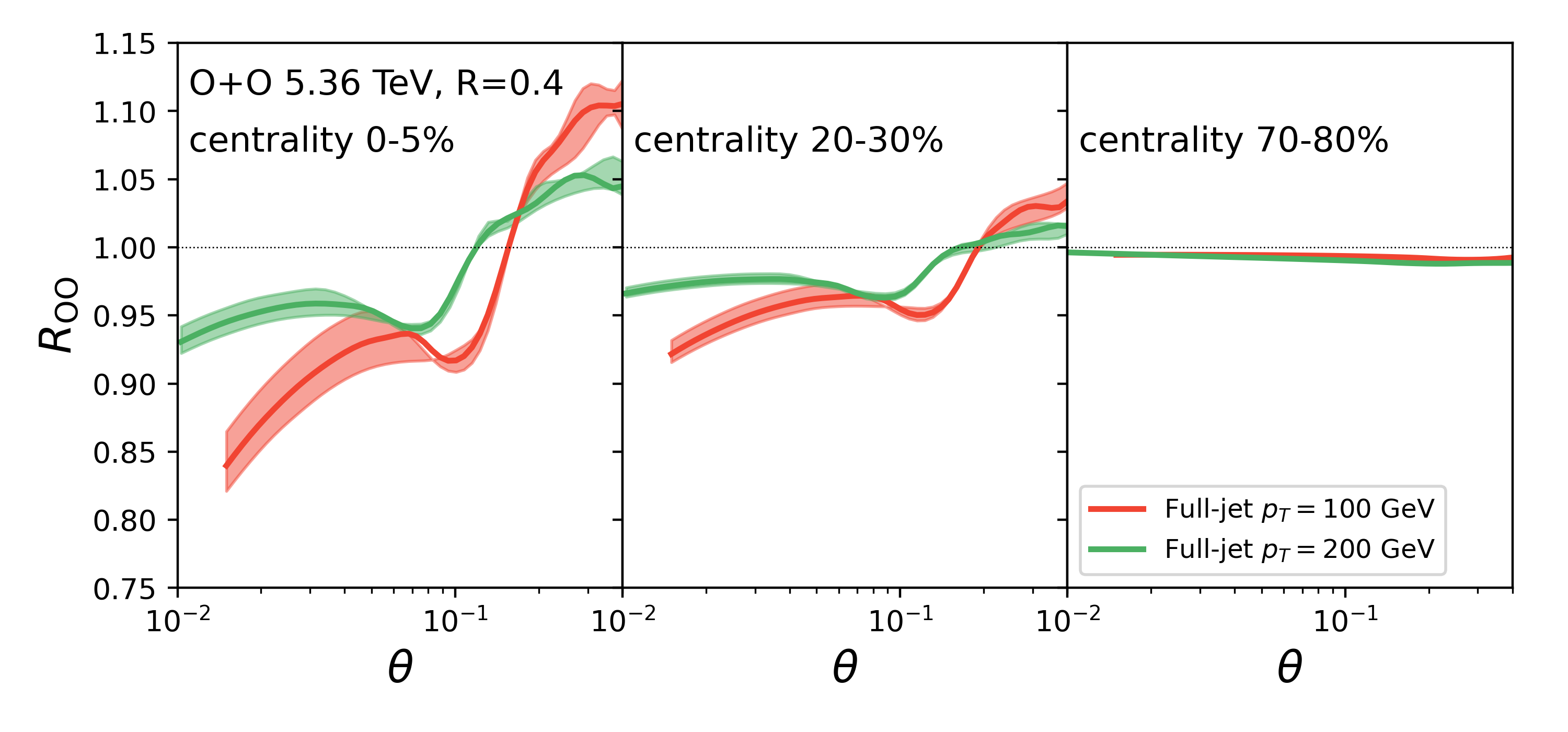}%
 }
 \caption{Left: nuclear modification of the EEC in minimum-bias 
 $p$--Pb collisions at $\sqrt{s}=5.02$ TeV compared 
 with preliminary ALICE measurements~\cite{ALICE}. 
 Right: predictions for O--O collisions at 
 $\sqrt{s}=5.36$ TeV for different jet transverse 
 momenta and centrality classes. Both results are obtained 
 for jets with $R=0.4$. The uncertainty bands correspond to variations of the LPM matching scale.}
 \label{fig:phenomenology}
\end{figure}

We apply the framework developed above to $p$-Pb and O-O collisions, averaging the medium-induced corrections over jet production points and propagation directions using hydrodynamic temperature profiles \cite{Shen:2014vra, Ke:2022gkq}, as described in Ref.~\cite{Ke:2025ibt}. The calculation incorporates both medium-induced modifications to the collinear radiation within the jet and the effects of jet energy loss, making the ratio sensitive to modifications of the internal jet substructure as well as to changes in the relative quark and gluon jet fractions due to flavor dependent energy loss. In the left panel of Fig.~\ref{fig:phenomenology}, we compare our results with preliminary ALICE measurements in $p$-Pb collisions, using the approximate relation $p_T^{\rm ch\,jet}\simeq(2/3)p_T^{\rm full\,jet}$ to account for the average charged energy fraction. 

Our calculation describes the suppression observed in the perturbative small-angle region and its reduction with increasing jet transverse momentum. The inclusion of medium-induced corrections to the anomalous dimensions plays an important role in describing this angular dependence. Our predictions for O-O collisions, shown in the right panel of Fig.~\ref{fig:phenomenology}, exhibit a similar suppression at small angles and an enhancement at larger angles. The modification becomes more pronounced for lower jet transverse momenta and more central collisions, consistent with the dependence of $w_{\rm med}$ on the medium length and jet transverse momentum. While our analysis focuses on the perturbative region, a description of the EEC over the entire angular range would require accounting for hadronization at small angles and medium response at larger angles.

\section{Conclusions}
In this work, we have studied how interactions with nuclear matter modify the scale evolution of energy-energy correlators within SCET$_{\rm G}$ at first order in opacity. Our calculation of the quark and gluon EEC jet functions reveals a Coulomb logarithm in the non-contact contribution and identifies a perturbative angular region in which the anomalous dimensions receive medium-induced corrections.
The LPM scale plays a central role in this picture, separating the angular regions where collinear evolution is sensitive to the medium from those where it remains vacuum-like. The phenomenological relevance of these effects is particularly apparent in small collision systems, where the inclusion of medium-modified evolution is important for describing the angular dependence of the EEC measured by ALICE in $p$-Pb collisions. Looking forward, measurements of energy correlators across different collision systems, jet transverse momenta, and centralities will provide an opportunity to explore how the properties of the QCD medium manifest themselves in the dynamics of collinear radiation. The extension of this framework to higher-point energy correlators and heavy-flavor jets opens up further interesting directions for studying the dynamics of jets in nuclear matter.

\paragraph{Acknowledgments:}
I thank Weiyao Ke and Ivan Vitev for collaboration on the work presented here. This work was supported by the U.S. Department of Energy through the Laboratory Directed Research and Development program at Los Alamos National Laboratory, operated by Triad National Security, LLC, under Contract No.~89233218CNA000001.

\end{document}